# Adaptive Hotspot Mapping in Microwave Sintering via Latent-Space Bayesian Inference

**Bashu Aman[a], Liwei Wang[b], B. Reeja-Jayan[c,*]**

Carnegie Mellon University, Department of Mechanical Engineering, Pittsburgh, PA 15213, USA

[a] ORCiD: 0000-0002-0794-9978 [b] ORCiD: 0000-0002-2777-9718 [c] ORCiD: 0000-0002-6959-6290

*Correspondence: 5000 Forbes Ave, Pittsburgh, Pennsylvania, 15213, USA (bjayan@andrew.cmu.edu)

## Abstract

In microwave (MW) sintering, SiC susceptors are the primary energy absorbers that heat enclosed low-dielectric ceramics above 1500℃ within minutes, but they also create undesirable local hotspots. While multiphysics models can capture this behavior, traditional parametric sweeps are computationally heavy for designing hotspot-safe susceptor enclosures under extreme (>3 kW) MW operation. Here, we introduce a Bayesian framework that embeds discrete susceptor topologies into a two-dimensional latent space and adaptively predicts hotspot and sample temperatures over MW power ramp rates of 250-5000 W/min. After only 14 iterations, the adaptive framework learned square, pentagon, and hexagon enclosure-specific temperature maps with uncertainty of ~10-12℃ and prediction accuracy of ~10-40℃ relative to full-physics models, requiring only 29 full simulations in total. Learned latent space reveals that square and hexagon enclosures drive distinct thermal behaviors, with pentagon occupying intermediate regime. Hexagonal topology exhibits the highest variability, requiring 7-8 infill samples due to sub-millimeter inter-susceptor spacing that intensifies electric fields up to ~0.30 MV/m and broadens hotspot regions from ~148 (square) to ~258 nodes. At aggressive ramping (>4000 W/min), limited heat-transfer reduces sample temperature by ~200℃ despite >1 kW input power. By jointly analyzing hotspot and sample temperatures, we identify hotspot-safe operating windows (over 1200-2000℃) for high-density sintering.

## Acknowledgements

This work was supported by the US National Science Foundation CAREER Award (CMMI1751605). We acknowledge Dr. Pranjali Muley at National Energy Technology Laboratory Morgantown for assistance with integrating the input design space in the microwave simulation model. We appreciate Dr. Shwetha Kumar for assistance with debugging the simulation model. We acknowledge Computing Services at Carnegie Mellon University for providing access to COMSOL Multiphysics and MATLAB.

# 1 Introduction

Microwave (MW) processing, typically operating at 2.45 GHz, has been studied extensively for several decades as a high-speed sintering method capable of enabling rapid mass transport and densification of ceramic geometries within minutes (Karayannis, 2016; Brosnan et al., 2003). Despite this promise, large-scale industrial adoption of MW sintering remains limited due to persistent challenges in achieving uniform and controllable heating (Aman et al., 2024). Most MW sintering systems employ an indirect or hybrid heating approach, wherein high-dielectric and electrically conductive susceptors surround ceramic parts to promote uniform heating of complex geometries (Kaushal & Singh, 2026; Aman et al., 2026; Amri & Saidane, 2003). However, a long-standing challenge of undesirable hotspot formation persists, which can locally overheat, melt, or crack critical regions within the susceptor-ceramic assembly (Manière et al., 2019; Shen et al., 2022; Wakai, 2026). These hotspots arise when MW energy concentrates at conductive susceptor surfaces, particularly at sharp corners and narrow gaps, leading to electric-field (EF) intensification and localized thermal runaway (Rybakov & Volkovskaya, 2019; Qiao & Xie, 2016; Musho et al., 2018).

Recently, hotspot modelling in microwave sintering has gained traction through multiphysics simulations that couple electromagnetic fields with heat transport and ceramic material properties (Jerby, 2017; Lu et al., 2025). In such studies, regions of maximum EF are often identified for specific susceptor configurations, and corresponding temperatures are extracted from the resulting thermal fields. Representative examples include modelling hotspot formation for a ceramic sample placed between parallel susceptors (Riedel & Svoboda, 2006) or enclosed within a susceptor box geometry (Akinwekomi et al., 2020). However, these simulations are typically performed deterministically for fixed geometries and operating conditions, requiring complete re-simulation for each new susceptor arrangement or MW processing parameter. As a result, these approaches lack the adaptability needed to efficiently explore hotspot behavior across design spaces involving both geometric and processing variations (Toossi et al., 2015; Lu et al., 2025). Although parametric sweeps can be conducted (Zhang, 2020), they often require hundreds of high-fidelity simulations to map the full landscape of safe (hotspot-free) and unsafe (hotspot-prone) operating conditions.

To reduce this computational burden, response surface models (RSMs) have been developed to emulate multiphysics simulation outputs as functions of controllable MW inputs (Koziel & Pietrenko-Dabrowska, 2024; Koziel et al., 2013; Tian & Voskuijl, 2015). These surrogate models, often built using Gaussian Processes (GPs), approximate the relationship between input parameters and responses while also providing uncertainty estimates. GPs have been successfully applied to emulate thermal fields, residual stresses, and process outcomes in advanced manufacturing contexts such as additive manufacturing (Li & Polydorides, 2022; Vohra et al., 2020). By capturing both predictions and uncertainties, GP-based models can reduce the number of full physics simulations by more than 90% (Sung et al., 2018). However, traditional RSMs are typically limited to quantitative inputs (e.g., MW power, dwell time, maximum temperature) and rarely encode qualitative geometric features, such as susceptor arrangement types, which are inherently discrete or categorical in nature, yet play a decisive role in EF localization and hotspot formation.

To overcome this limitation, Gaussian Process models have recently been extended to the Latent Variable Gaussian Process (LVGP) framework, which embeds qualitative or categorical variables into a continuous latent space learned from the data (Zhang et al., 2020; Wang et al., 2021; Wang et al., 2022). This approach enables the model to capture underlying physical correlation between discrete design choices, such as different susceptor geometries, that strongly influence MW heating behavior. The resulting low-dimensional latent representation improves prediction accuracy while providing interpretable relationships among geometrical configurations (Lawrence, 2003). LVGP models are often trained using design of experiments strategies such as Latin Hypercube Sampling (LHS) to initially explore the input space (Tao et al., 2021). However, static sampling alone is inefficient, as it allocates samples uniformly rather than focusing on regions near optimal or high-risk responses that are more informative for modeling and downstream tasks.

To address this, Bayesian Optimization (BO) is frequently integrated with LVGP to enable adaptive sampling (Chen et al., 2024; Yerramilli et al., 2023). In the LVGP-BO framework, an acquisition function, such as uncertainty reduction, lower confidence bound, expected improvement, or probability of improvement, guides the selection of new sampling points that maximize information gain (Chen et al., 2024). After each iteration, new simulation data are appended to the model, refining the posterior distribution and accelerating convergence toward regions of interest. In this way, the model adaptively samples points that contribute the most to the task objectives, thereby achieving comparable performance with substantially fewer sampling points.

LVGP-BO has recently been applied to intelligent manufacturing problems involving qualitative design variables. For example, one study optimized anti-reflection coatings for silicon solar cells by embedding material categories into a latent space, revealing that the material groups with moderate refractive indices and lower flux losses achieved higher absorption (Zhang et al., 2020). Another study optimized metal-organic framework designs by mapping discrete building blocks into a continuous latent space to efficiently predict adsorption performance (Comlek et al., 2023; Comlek et al., 2024). More broadly, recent advances in data-driven optimization have demonstrated strategies for navigating complex design and control spaces (Ravi et al., 2025; You et al., 2024; Gao et al., 2025). In the MW domain, prior work has applied surrogate modeling and optimization to device-level problems, such as tuning waveguide components (He et al., 2020), minimizing reflected power using mechanistic models combined with neural networks (Yang & Chen, 2021; Yan et al., 2018), or optimizing spectral responses of MW devices using BO (Garbuglia et al., 2022). However, none of these studies directly address the MW heating process itself, where ceramic materials are sintered under strong electromagnetic-thermal coupling, nor do they explicitly treat qualitative susceptor geometry as a first-class design variable in hotspot prediction.

Here, we address hotspot formation in ceramic MW sintering by introducing an adaptive LVGP-BO framework (Fig. 1) that maps EF-intensified hotspot temperatures and ceramic sample temperatures across both qualitative susceptor geometries and quantitative MW processing parameters. We apply our recently developed LVGP-BO methodology to the hotspot problem (Chen et al., 2024). Specifically, discrete susceptor configurations are embedded into a latent space while the MW power ramp rate and maximum assembly temperature are jointly modeled as quantitative inputs. Beyond predicting hotspot and sample temperatures, this framework identifies safe and unsafe operating zones in MW ceramic sintering, providing practical guidance for process design and control. This approach enables efficient prediction of hotspot behavior across a high-dimensional design space with substantially reduced computation. This work can advance the practical adoption of MW sintering for industrial-scale intelligent ceramic manufacturing (Kaur et al., 2025).

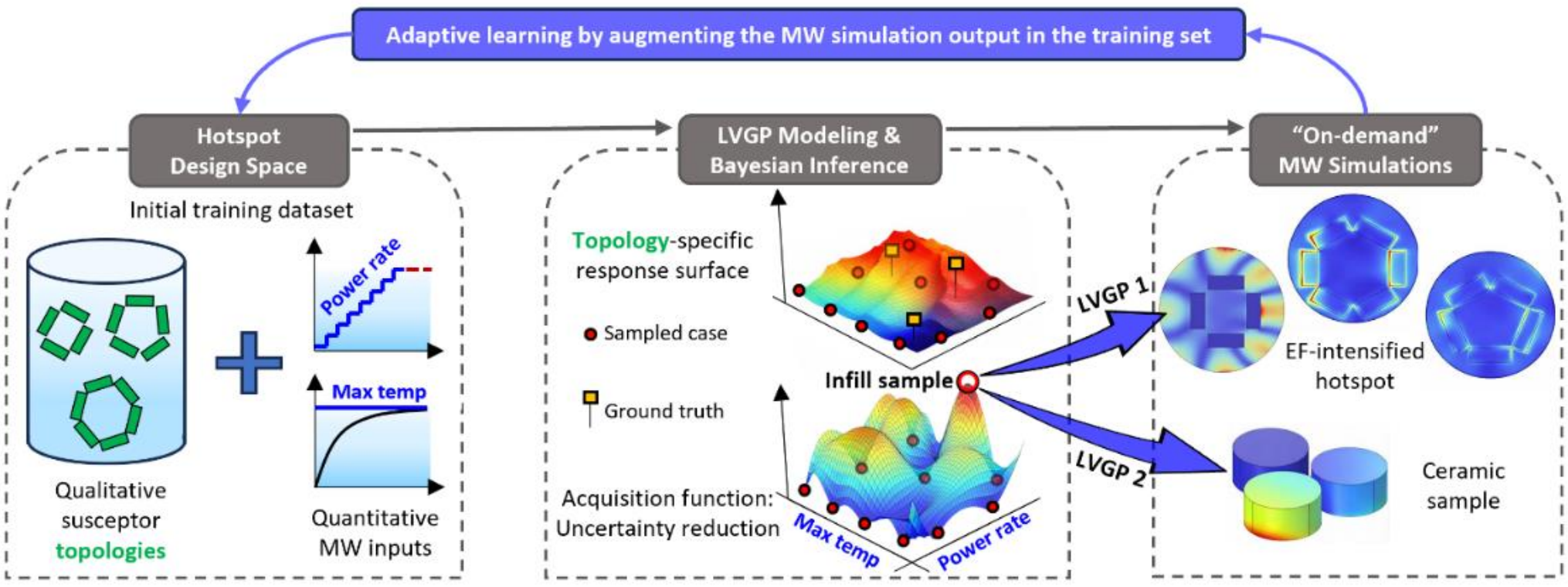

**Fig. 1** Schematic of the LVGP-BO framework: The input design space comprises qualitative susceptor topologies and quantitative microwave (MW) processing parameters. These inputs are embedded within a LVGP model and coupled with Bayesian optimization to construct topology-specific response surfaces through adaptive sampling. Two separate LVGP models are trained to predict (i) electric field (EF)-intensified hotspot and (ii) sample temperatures. At each iteration, on-demand MW multiphysics simulations are performed to annotate new design points selected based on uncertainty reduction as the acquisition function, and the resulting data are augmented into the training set for active learning. Model predictions are validated against ground-truth simulations to ensure convergence and accuracy.

# 2 Methods

## ***2.1 Design space for hotspot mapping***

### *2.1.1 Latent and quantitative input space*

Fig. 2a shows the 6 kW, 2.45 GHz multimode MW reactor setup used to uniformly sinter $Al_2O_3$ using SiC susceptors. The controllable inputs governing hotspot formation during sintering include both qualitative and quantitative factors. Qualitative factors correspond to the geometrical arrangement of the sample-susceptor assembly, specifically, how susceptors are positioned around the $Al_2O_3$ sample, while quantitative factors include the input MW power, heating rate, hold time, and cooling time.

For the qualitative variable in our LVGP-BO framework (Fig. 1), we selected three closed susceptor arrangements: square, pentagon, and hexagon (Fig. 2b), which were identified as viable configurations for reaching the target sintering temperature without thermal stalling (Aman et al., 2026). These arrangements represent distinct geometric symmetries that strongly influence EF distribution and hotspot formation.

For the quantitative variables, we selected the MW power ramp rate and the maximum assembly temperature, as these parameters implicitly govern the effective heating rate, reflected power, and the severity of hotspot formation. After correcting for reflected power, MW power ramp rates were varied from 250 to 5000 W/min. These ranges were informed by a systematic power rate sweep study spanning orders of magnitude (10, 100, and 1000 W/min), as shown in Fig. S1 and Fig. S2 (Online Resource). The results indicate that power ramp rates above ~100 W/min are sufficient to heat the sample-susceptor assembly beyond 1500℃, the temperature required to achieve >95% density in $Al_2O_3$ (Jimenez et al., 2024). The maximum assembly temperature was varied from 1200 to 2000℃, spanning the onset of necking through temperatures approaching the melting point of $Al_2O_3$ (Jimenez et al., 2019).

### *2.1.2 Input space integration in the microwave (MW)-ceramic multiphysics model*

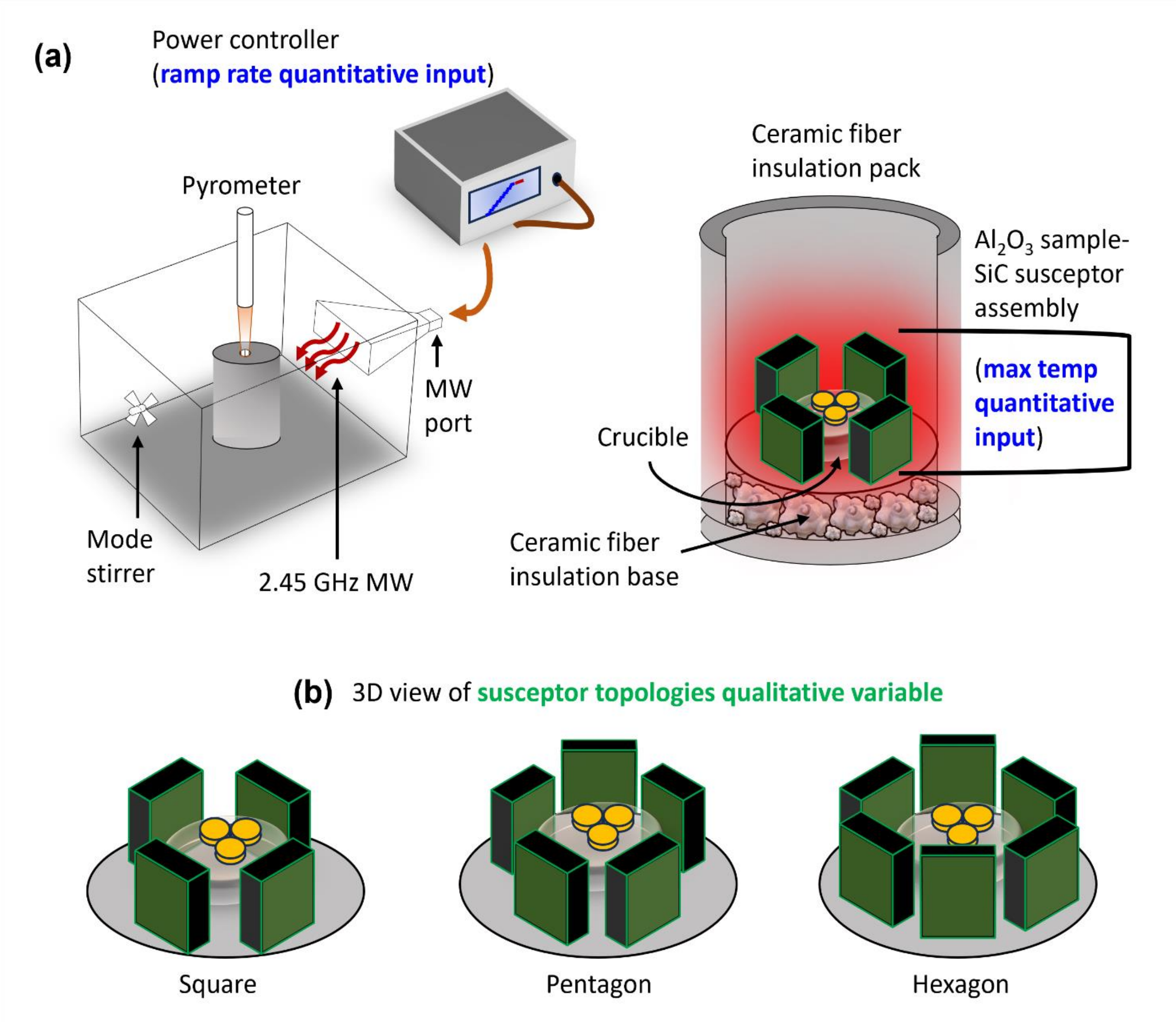

**Fig. 2** (a) Schematic of the 2.45 GHz multimode MW reactor (left) and cutaway view of the ceramic-fiber insulation pack (right). The power controller delivers the prescribed MW power ramp rate through the port; the mode stirrer is manually adjusted to manage reflected power; and a pyrometer measures the sample surface temperature. The insulation pack houses three $Al_2O_3$ samples between SiC susceptors, supported on an $Al_2O_3$ crucible that sets the maximum (max) assembly temperature (temp) in the modeling simulations. (b) 3D view of susceptor arrangements (topologies), showing square, pentagon, and hexagon configurations used as qualitative variables.

We used an experimentally validated coupled electromagnetic wave-heat transfer model, implemented in COMSOL Multiphysics 6.0®, which simulates temperature evolution with an accuracy within 10-20%, as established in our previous work on susceptor-assisted MW sintering of powder-pressed $Al_2O_3$ samples in ambient atmosphere (Aman et al., 2026). In that prior study, the dielectric permittivity and dielectric loss of $Al_2O_3$ and SiC at 2.45 GHz were measured experimentally (Baeraky, 2002; Huang et al., 2007; Seltzman & Wukitch, 2019). In addition, the entire base of the sample-susceptor assembly was assumed to be an $Al_2O_3$ crucible.

These assumptions simplify the boundary conditions while accurately capturing the dominant energy absorption mechanisms without introducing unnecessary fitting parameters.

The model included three susceptor arrangement cases (square, pentagon, and hexagon), which served as the qualitative variable groups in the LVGP framework. All three arrangement cases were modeled using the same mesh-generation strategy and COMSOL solver settings, as reported in our previous work (Aman et al., 2026). This enabled comparison of hotspot regions through node counts under comparable mesh discretization conditions. A mesh-independent spatial measure could also provide the physical extent of the hotspot regions. To integrate the defined quantitative input design space, we incorporated function operators and boundary condition add-ons into the multiphysics model. The MW reactor used a WR340 waveguide, with the input opening serving as a $TE_{10}$ excitation port through which the MW power enters the reactor. This port boundary condition was implemented using a function operator add-on by introducing a Port Power function node within the Electromagnetic Waves, Frequency Domain interface, enabling the model to accept the MW power ramp rate as a time-dependent input variable at the excitation port.

The maximum assembly temperature was incorporated as a second quantitative input variable through a time-dependent stop-condition event in the solver. This event employs an implicit termination criterion that halts the MW heating simulation once the maximum assembly temperature is reached. The event is triggered using the indicator state

$$g(t) = T_{max}(t) - T_{max,defined},\ T_{max} = comp.maxop(comp.T), \tag{1}$$

where $T_{max}(t)$ is the instantaneous maximum temperature within the sample-susceptor assembly, computed using a maximum operator (*maxop*) applied to the local temperature field $T$ over the full computational domain (*comp*). The event activates when $g(t)$ crosses zero, i.e., when the assembly first reaches the defined maximum assembly temperature, $T_{max,defined}$ in the design space.

## ***2.2 Latent variable gaussian process-Bayesian optimization (LVGP-BO) formulation***

In this section, we introduce the mathematical formulation underlying LVGP fitting and prediction over the design space (Section 2.2.1). We then describe the LVGP-BO framework, including initialization of the training dataset (Section 2.2.2) and the adaptive BO strategy used for active learning of hotspot and sample temperature behavior (Section 2.2.3). Finally, Section 2.2.4 outlines the ground-truth simulation framework used to validate model predictions and assess convergence.

### *2.2.1 LVGP: fitting and prediction*

We considered a modeling space with $\boldsymbol{w} = [\boldsymbol{x}^T, t]^T$ where $\boldsymbol{x} = [x_1, x_2]^T \in R^2$ are the quantitative design variables (MW power rate, maximum assembly temperature) and $t$ is the susceptor arrangement (topology), a qualitative variable that has three design options, i.e., $t = \{\text{square}, \text{pentagon}, \text{hexagon}\}$. For real physics models, we assume that there exist underlying quantitative variables $\boldsymbol{\vartheta}(t)$ that can explain the effects of the qualitative variable $t$ on the outputs, although these variables are typically unknown (Chen et al., 2024). Using LVGP, we approximate the underlying $\boldsymbol{\vartheta}(t)$ space with a learned two-dimensional (2D) latent space $\boldsymbol{z}(t) = [z_1(t), z_2(t)]^T \in R^2$ through statistical inference, preserving the correlations (mutual distances) between categories. Based on previous study, a 2D latent space which is usually sufficient in most engineering designs (Zhang et al., 2020; Prabhune et al., 2023). With the learned 2D latent vector, the design space, $\boldsymbol{w} \in R^{(2+1)}$, transforms to $\boldsymbol{h} = [\boldsymbol{x}^T, \boldsymbol{z}(t)^T]^T \in R^{(2+2)}$ and becomes purely quantitative. Theoretically, the LVGP formulation places the first topology at the origin, the second along the $z_1$-axis, and the third in the $z_1$-$z_2$ plane, forming a 2D triangle. In 2D space, the latent variables can move freely during optimization, avoiding covariance singularity, unlike in 1D (Zhang et al., 2022). The relative distances between them determine the relationships among topology categories. As long as these mutual distances are preserved, rotation, reflection, or equivalent transformations of the latent arrangement do not change the inferred relationships.

We fitted two separate LVGP models for two desired responses: maximum hotspot temperature in the assembly (LVGP-1) and maximum temperature in the $Al_2O_3$ samples (LVGP-2). For each of them, a single response GP model with a prior constant mean $\mu$ describes the mean response at any given point in the design space $\boldsymbol{h}$. A zero-mean GP captures the variance of the response through prior variance $\sigma^2$ and correlation function $r(\boldsymbol{h}, \boldsymbol{h}')$, using a covariance function

$$K(\boldsymbol{h}, \boldsymbol{h}') = \sigma^2 \cdot r(\boldsymbol{h}, \boldsymbol{h}'). \tag{2}$$

$K(\boldsymbol{h}, \boldsymbol{h}')$ correlates the responses at any input point pairs $\boldsymbol{h}$ and $\boldsymbol{h}'$ in the MW power rate, maximum assembly temperature and susceptor topology design space. For our two-quantitative, one-latent variable problem, amending the commonly used Gaussian correlation function, that ensures points close in the design space exhibit similar output patterns, gives

$$r(\boldsymbol{h}, \boldsymbol{h}') = \exp\left(\sum_{i=1}^{2} \varphi_i (x_i - x_i')^2 - (\|z_1 - z_1'\|_2^2 + \|z_2 - z_2'\|_2^2)\right), \tag{3}$$

where $\varphi_i$ is a scaling parameter for a quantitative variable $x_i$, while the latent variable $\boldsymbol{z}\,(t)$ does not require such scaling parameters, as scaling is absorbed into the latent parameterization. During training, we estimate the parameters $\mu$, $\sigma$, $\varphi$ and the 2D mapped latent variables $\boldsymbol{z}\,(t)$, over a design space with $n$ number of data points, solving for Maximum Likelihood Estimation (MLE) that maximizes the log-likelihood function,

$$l(\mu, \sigma, \varphi, z) = -\frac{n}{2}\ln(2\pi\sigma^2) - \frac{1}{2}ln|\mathbf{R}(\boldsymbol{z}, \boldsymbol{\varphi})| - \frac{1}{2\sigma^2}(\mathbf{y} - \mu\mathbf{1})^T \mathbf{R}(\boldsymbol{z}, \boldsymbol{\varphi})^{-1}(\mathbf{y} - \mu\mathbf{1}), \tag{4}$$

where $\mathbf{R}$ is the $n \times n$ correlation matrix with correlation function $r$ between $h^i$ and $h^j$ design points for $i, j = 1,2,3, \ldots, n$, $\mathbf{1}$ is a $n \times 1$ vector of ones, and $\boldsymbol{y} = [y^1, y^2, \ldots, y^n]^T$ is the observed response vector for each of the maximum hotspot temperature $\boldsymbol{y_1}$ and the maximum sample temperature $\boldsymbol{y_2}$ cases. After separate training of these two LVGP models, we obtain the respective MLE of the hyperparameters $\mu$, $\sigma^2$ as $\hat{\mu}$ and $\hat{\sigma}^2$ respectively. Post training, the predictive mean $\hat{y}$ and variance $\hat{s}^2$ of the LVGP response model at the arbitrary new design point $\boldsymbol{w}^*$ in the MW power rate, maximum assembly temperature, and susceptor topology design space with the training sample $\boldsymbol{w}^{(i)}$ is given as

$$\hat{y}\,(\boldsymbol{w}^*) = \hat{\mu} + \left[r\left(\boldsymbol{w}^*, \boldsymbol{w}^{(1)}\right), \ldots, r\left(\boldsymbol{w}^*, \boldsymbol{w}^{(n)}\right)\right]\mathbf{R}^{-1}(\boldsymbol{y} - \hat{\mu}\mathbf{1}) \tag{5}$$

$$\begin{aligned}
&\hat{s}^2\,(\boldsymbol{w}^*) = \hat{\sigma}^2(\left[r\left(\boldsymbol{w}^*, \boldsymbol{w}^{(1)}\right), \ldots, r\left(\boldsymbol{w}^*, \boldsymbol{w}^{(n)}\right)\right] - \\
&\left[r\left(\boldsymbol{w}^*, \boldsymbol{w}^{(1)}\right), \ldots, r\left(\boldsymbol{w}^*, \boldsymbol{w}^{(n)}\right)\right]\mathbf{R}^{-1}\left[r\left(\boldsymbol{w}^*, \boldsymbol{w}^{(1)}\right), \ldots, r\left(\boldsymbol{w}^*, \boldsymbol{w}^{(n)}\right)\right]^T
\end{aligned} \tag{6}$$

This LVGP formulation was previously compared with a benchmark numerical GP that treated all variables as numerical inputs (Zhang et al., 2022; Cuesta Ramirez et al., 2022). The study examined whether categorical variables (e.g. susceptor topology) could be treated independently using numerical representations in a higher-dimensional space. It was observed that the latent representation in LVGP provided better accuracy than the standard GP representation. This comparison can further be extended to polynomial response surfaces or one-hot encoding-based GPs. Benchmarking can also be done against state-of-the-art physics-informed data-driven surrogate practices (Jindal et al., 2026).

### *2.2.2 Initial training dataset*

To evenly explore quantitative design space, we used Latin Hypercube Sampling (LHS) to initialize five points for each design level of the susceptor topology qualitative variable. Table 1 lists the LHS design points for each susceptor topology, yielding a total of 15 independent points in the initial training input set whose outputs are collected from the MW-ceramic multiphysics simulation model. Sensitivity to initialization study of LVGP approach is done in our previous work (Chen et al., 2024).

**Table 1** Initial training input set comprising five LHS design points for each topology level, $t$ (square, pentagon, hexagon), totaling 15 simulations.

| LHS Design Point | MW Power Rate, $x_1$ (W/min) | Max Assembly Temp, $x_2$ (°C) |
| --- | --- | --- |
| **1** | 275 | 1272 |
| **2** | 1358 | 1394 |
| **3** | 2485 | 1962 |
| **4** | 3522 | 1670 |
| **5** | 4747 | 1776 |

### *2.2.3 Adaptive sampling framework*

Fig. 3 illustrates the computationally efficient sampling framework used within the BO loop. It uses LVGP model to capture the correlation between the input design variables (MW power rate, maximum assembly temperature, susceptor topology) and two separate output responses: maximum hotspot temperature (LVGP-1) and maximum sample temperature (LVGP-2). After LHS training data initialization (i.e., output response collection from the multiphysics model) and subsequent LVGP fitting, the surrogate is evaluated over the design space. The BO framework then determines “*which location*” as the next sampling data point by optimizing an acquisition function that quantifies the expected utility or information gain associated with different candidate samples.

Our goal is to map maximum hotspot and sample temperatures. Accordingly, for the two LVGP models (LVGP-1 and LVGP-2), we define the acquisition functions based on the uncertainty estimates, so that the next design point $\boldsymbol{w}_{\boldsymbol{next}}$ is selected as the location of highest predictive uncertainty, thereby reducing overall uncertainty through simulation queries:

$$\boldsymbol{w}_{\boldsymbol{next}} = \arg\max_{\mathrm{w}} \mathrm{AF}(\boldsymbol{w}), \tag{7}$$

where $\mathrm{AF}(\boldsymbol{w})$ is LVGP-predicted variance that directs sampling toward regions where the surrogate model is most uncertain.

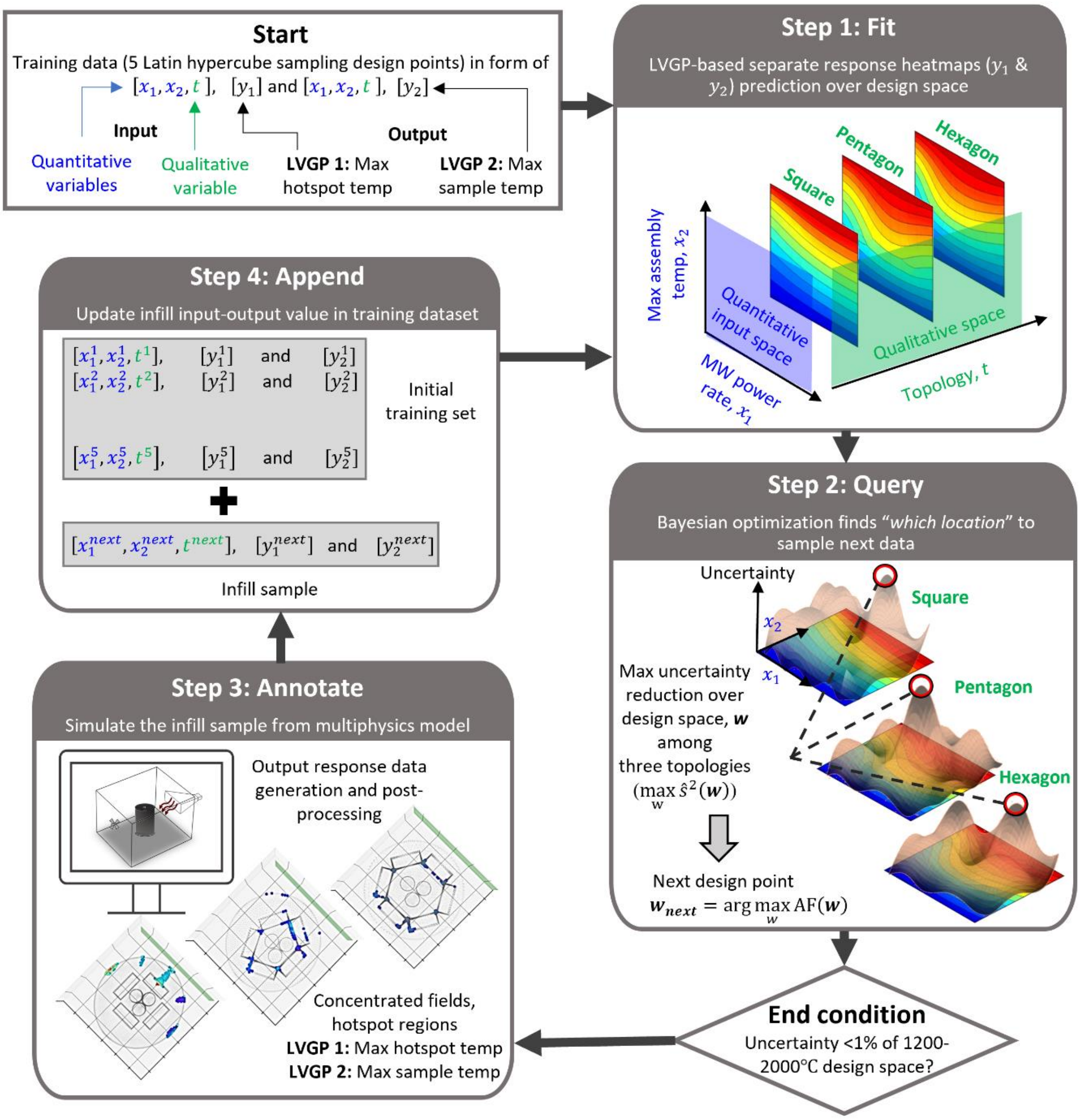

**Fig. 3** Flowchart of the adaptive sampling framework within the Bayesian Optimization (BO) loop.

To prevent the optimizer from wasting evaluations on unproductive regions of the design space and accelerate optimization, we incorporated probability of improvement (PI)-biased masking (Tsai et al., 2022) to steer sampling toward both promising (high PI) and informative (high uncertainty) regions. We calculate PI for each candidate point using the LVGP posterior mean $\hat{y}$ and variance $\hat{s}^2$ as

$$\mathrm{PI}(\boldsymbol{w}) = \rho\left(\frac{y_{target}-\hat{y}(\boldsymbol{w})-\epsilon}{\hat{s}(\boldsymbol{w})}\right) \tag{8}$$

where $y_{target}$ is the minimum response temperature improvement we are seeking when reducing temperature uncertainty during training, $\epsilon = 0.01$ is a defined small offset representing a 1% improvement threshold relative to the normalized objective range, and $\rho$ converts the improvement into probability using standard normal cumulative distribution function (CDF). PI is a masking applied before our uncertainty reduction objective. In Equation (8), “improvement” corresponds to obtaining a temperature at a design point which is better than the current best predicted temperature, resulting in a higher PI. We used probability specifically to incorporate the knowledge of the uncertainty of the GP model ($\hat{s}$). Bias mask $\mathrm{B}(\boldsymbol{w})$ retains points with near-maximal PI using the tolerance band $\tau = 0.001$ and evaluates the acquisition function $\mathrm{AF}(\boldsymbol{w})$ only at those points, while all other regions are strongly penalized as

$$\mathrm{AF}(\boldsymbol{w}) = \begin{cases} \hat{s}^2(\boldsymbol{w}), & \text{if } \mathrm{B}(\boldsymbol{w}) = 1 \\ -\infty, & \text{otherwise} \end{cases}, \quad \mathrm{B}(\boldsymbol{w}) = \begin{cases} 1, & \text{if } \mathrm{PI}(\boldsymbol{w}) \geq \max\limits_{\mathrm{w}} \mathrm{PI}(\boldsymbol{w}) - \tau \\ 0, & \text{otherwise} \end{cases} \tag{9}$$

Study on other acquisition functions such as expected improvement and variance reduction with our LVGP approach is done in our previous work (Chen et al., 2024).

Once next design point $\boldsymbol{w}_{\boldsymbol{next}}$ with maximum uncertainty reduction ($\max\limits_{\mathrm{w}} \hat{s}^2(\boldsymbol{w})$) is identified, the posterior step in the framework involves appending $\boldsymbol{w}_{\boldsymbol{next}}$ in the training input data of the LVGP model for fitting. Multiphysics model simulates the infill sample, and the corresponding output is updated in the training set for next iteration. Adaptive sampling and response optimization proceed iteratively through the BO loop. This process terminates once the maximum hotspot (LVGP-1) and sample temperature (LVGP-2) responses converge, specifically when temperature uncertainty falls below the acceptable 1% threshold of the 1200-2000℃ design space. The predictive mean $\hat{y}$ and variance $\hat{s}^2$ from the LVGP response models are evaluated on a uniform $40 \times 40$ grid spanning the quantitative design space $(x_1, x_2)$ for each topology. The resulting scattered grid evaluations are then rendered as continuous uncertainty and response surfaces using Delaunay triangulation (Miky et al., 2023), which avoids additional smoothing or grid-based interpolation beyond the model predictions. The pseudo-code of the adaptive sampling with LVGP is elaborated in Algorithm 1.

**Algorithm 1** LVGP-based Bayesian Adaptive Sampling

**Given:** Initial training set $\mathcal{D}_{train} = \{\boldsymbol{w}_{train}, y_{train}\}$ with LHS simulations, where $\boldsymbol{w} = (x_1, x_2, t)$; $x_1$ and $x_2$ are quantitative variables (MW power rate and maximum assembly temperature), and $t$ is the three-level qualitative susceptor topology.

**Goal:** Adaptively learn separate hotspot and sample temperature responses with minimum full-physics simulations.

**Define:** Two LVGP models, probability of improvement (PI), and GP predictive variance $\hat{s}^2(\boldsymbol{w})$.

**Step 0:** Train the two LVGP models with $\mathcal{D}_{train}$. For each model:

**While** *stopping criterion = maximum adaptive iterations is not True* **do**

1. Generate LHS candidate points over the quantitative–qualitative design space.

2. Calculate PI and identify the biased candidate region (Equations (8) and (9)):

   $$PI(\boldsymbol{w}) \geq \max_{\boldsymbol{w}} PI(\boldsymbol{w}) - 10^{-3}.$$

3. Select the next infill point with maximum GP uncertainty within the PI-biased region (Equations (7) and (9)):

   $$\boldsymbol{w}_{next} = \arg\max_{\boldsymbol{w}} \hat{s}^2(\boldsymbol{w}).$$

4. Simulate $\boldsymbol{w}_{next}$ using the multiphysics model to obtain $y_{next}$.

5. Update the training set:

   $$\mathcal{D}_{train} \leftarrow \mathcal{D}_{train} \cup \{(\boldsymbol{w}_{next}, y_{next})\}.$$

6. Re-train the LVGP and monitor GP uncertainty.

**End**

**Output:** Updated LVGP hotspot and sample temperature maps after the maximum number of adaptive iterations.

The LVGP-BO MATLAB code is provided in the data availability statement and implementation details are presented in our previous work (Chen et al., 2024). MLE bounds were [-2,2] initially and [-8,3] during refinement, with latent-coordinate bounds of [-3,3]. A nugget based on the minimum covariance eigenvalue was applied, with the regularization tolerance progressively reduced from $10^{-1}$ to $10^{-8}$. Convergence was safeguarded through bounded optimization and multiple MLE initializations. Ablation studies separating the effect of latent embedding from adaptive sampling and comparison with multi-objective BO baselines were also performed in our previous work (Chen et al., 2024).

### *2.2.4 Ground truth simulation framework*

**Table 2** Ten design points for ground truth validation set covering the MW power rate-maximum assembly temperature-susceptor topology space.

| LHS Design Point | MW Power Rate, $x_1$ (W/min) | Max Assembly Temp, $x_2$ (℃) | Susceptor Topology, $t$ |
| --- | --- | --- | --- |
| **1** | 2500 | 1600 | Square |
| **2** | 1250 | 1600 | Pentagon |
| **3** | 1000 | 1200 | Hexagon |
| **4** | 4750 | 1800 | Square |
| **5** | 3250 | 1200 | Hexagon |
| **6** | 3500 | 2000 | Pentagon |
| **7** | 4750 | 1400 | Pentagon |
| **8** | 3000 | 1800 | Pentagon |
| **9** | 2500 | 1200 | Square |
| **10** | 250 | 1600 | Pentagon |

To validate the response surfaces generated by the LVGP-BO framework for maximum hotspot temperature and maximum sample temperature, we computed the overall and topology-wise root mean square error (RMSE) and maximum absolute error (MAE) after each iteration. RMSE and MAE were evaluated on reserved test points whose ground truth responses were obtained directly from the multiphysics simulation model. In general, the LVGP model converges within 25-30 adaptive iterations (Zhang et al., 2020). Accordingly, we selected ~30% of the final training dataset (comprising the LHS initialization points plus the infill samples) as an independent validation set to assess the accuracy of the trained surrogate models. Table 2 lists the mutually independent validation design points, generated using a 3D Latin Hypercube sampler with a fixed reproducible seed of 20 over the MW power rate-maximum assembly temperature-susceptor topology design space. We augmented the LHS-based validation set from 6 to 10 design points. The MW power rate validation points were selected from the 250-5000 W/min range, using 250 W/min increments to capture both moderate and aggressive ramping conditions. The maximum assembly temperature points were chosen from the 1200-2000℃ range in resolvable 200℃ increments, reflecting the ~10-20% temperature variation band observed in our previous simulation-experiment validation work (Aman et al., 2026).

### ***2.3 Safe operating design space***

Previous results show that the maximum assembly temperature ($T_{max}$) typically occurs at the conductive SiC susceptors due to ohmic heating and their higher dielectric loss (Aman et al., 2026; Sharma, 2024). The generated heat then transfers into the central ceramic samples, producing temperature differences within the assembly. Therefore, we combine the two learned response surfaces, maximum hotspot temperature ($T_{hotspot}$) and maximum sample temperature ($T_{sample}$), to distinguish safe (hotspot-free) from unsafe (hotspot-prone) input conditions, evaluated through a safety score

$$Safety\ score = \frac{T_{sample}}{T_{max}} - max\left(0, \frac{T_{hotspot} - T_{max}}{T_t}\right), T_{Sample} \leq T_{max} \tag{10}$$

Using this metric, we generated auto-contour maps over an evenly discretized design space comprising 480 evaluation points (24 MW power ramp rates at 200 W/min resolution, consistent with the MW reactor least count, and 20 maximum assembly temperatures spanning the design space). The first term in the score was normalized by the maximum assembly temperature ($T_{max}$) to represent sample heating efficiency relative to the assembly, while the second term was normalized by an overheating tolerance ($T_t$) to penalize localized overheating above the target temperature. $T_t$ is an engineering tolerance based on our previous study (Aman et al., 2026), where simulated hotspot temperatures reached ~1620°C for a sample target temperature of ~1500°C. We therefore performed a sensitivity analysis by evaluating the mean score and standard deviation across the design space for overheating tolerances ($T_t$) of 75°C, 100°C, 125°C, 150°C, and 175°C. Higher scores therefore identify conditions where the sample approaches the target temperature while limiting localized overheating and associated thermal gradients.

# 3 Results and discussion

## ***3.1 Hotspot temperature***

### *3.1.1 Uncertainty convergence and validation*

The active learning LVGP-1 model achieved convergence in only 14 iterations (Fig. 4a), requiring a total of 29 multiphysics simulations, including 15 LHS initialization cases. The resulting response map (Section 3.1.2), enabled by this rapid convergence, is particularly valuable for MW reactor design and real-time process tuning using the LVGP-BO framework. In contrast, generating an equivalent map via a traditional parametric sweep would require hundreds of simulations.

A slight increase in the maximum hotspot temperature uncertainty between iterations 3 and 4 indicates that the LVGP-1 model explored a previously unvisited region of the design space. Consistent with this behavior, the ground truth validation plot (Fig. 4b) shows an increase in overall RMSE and MAE to ~30℃ and ~90℃, respectively, at iteration 4, reflecting that the model is not yet fully trained for newly explored regions at this stage.

To assess the role of exploration control, an additional 1D latent space study was performed without the bias mask $\mathrm{B}(\boldsymbol{x})$, i.e., without retaining points with near-maximal PI or strongly penalizing other regions. This led to more frequent transient increases in uncertainty across subsequent iterations, as shown in Fig. S3 (Online Resource). Such behavior indicates repeated excursions into sparsely sampled regions, unnecessarily increasing the number of required iterations beyond 15. In contrast, the bias mask effectively regulates the exploration tolerance during adaptive learning. The uncertainty evolution reveals large jumps during early transitions between unexplored regions. Once the algorithm focuses within a specific region, uncertainty decreases steadily as the model refines predictions before transitioning to exploitation.

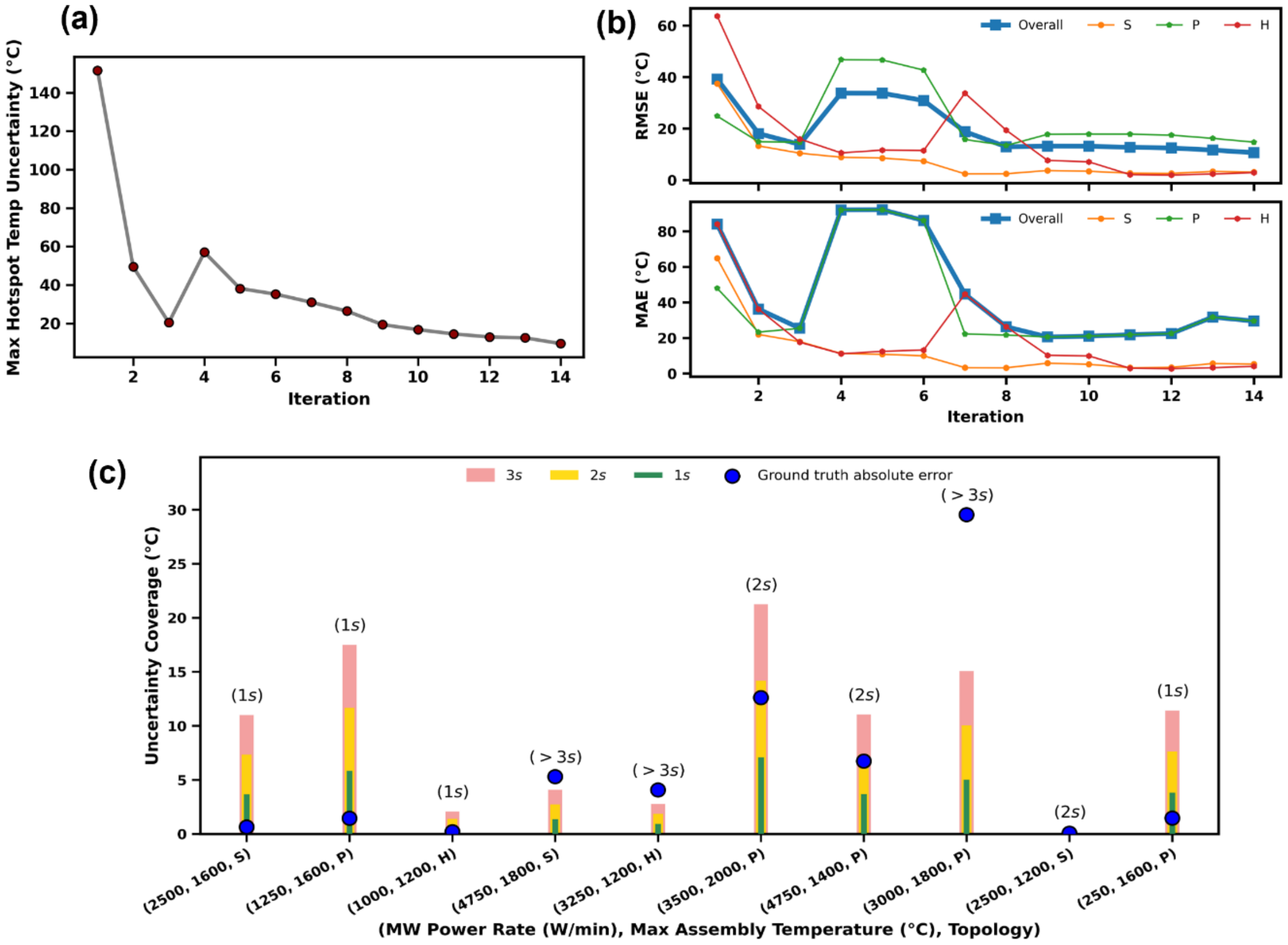

**Fig. 4** (a) Convergence of the LVGP-1 model using maximum (max) hotspot temperature (temp) uncertainty reduction as the objective function. (b) Validation of the LVGP-1 model against ground truth simulation data. (c) Uncertainty coverage plot evaluating model calibration by comparing prediction error at each independent validation point with the corresponding LVGP-1 predictive intervals of $1s$, $2s$, and $3s$, where $s$ is the predicted standard deviation. S: Square, P: Pentagon, H: Hexagon.

The ground truth RMSE and MAE validation profile in Fig. 4b further confirms the overall and topology-wise predictive accuracy of the LVGP-1 model for unseen design cases, with the hotspot temperature overall RMSE and MAE decreasing to ~10℃ and ~30℃ after 14 iterations. Smaller increases observed at the $4^{th}$ and $5^{th}$ iterations in overall error, and a more pronounced increase at the $7^{th}$ iteration in hexagon topology, arise from spatial variations in the sampled design space. Specifically, the ground truth validation points may lie closer to or farther from newly simulated and appended training points, leading to localized variations in prediction error. At the final iteration, 40% of the validation points fall within $1s$, 70% within $2s$, and 70% within $3s$ of the LVGP-1 predictive mean, indicating strong uncertainty coverage across the independent validation set (Fig. 4c). We also compared the adaptive Bayesian framework with a non-adaptive LHS framework. At the same 29-simulation budget, Bayesian sampling achieved lower uncertainty (9.5°C vs 27.3°C) than non-adaptive LHS. The design points used in the non-adaptive framework are provided in Table S1 (Online Resource).

The combined uncertainty surface shown in Fig. 5 provides a spatial representation of model uncertainty across the design space. Snapshots at iterations 1, 3, 9, and 14, annotated with the maximum uncertainty value at each iteration, directly correspond to the uncertainty convergence behavior in Fig. 4a. These snapshots illustrate how individual design points compare in uncertainty relative to others and how the LVGP-BO framework progressively refines the model. The non-uniform allocation of sampling points reflects intrinsic data diversity rather than sampling bias. Across 14 BO iterations, the maximum uncertainty ($\Delta$) decreased from 151.5°C at Iteration 1 to 8.4-9.5°C at Iteration 14, corresponding to an approximately 94% reduction across all three topologies. The iteration-wise maximum shifted from (5000 W/min, 1200 °C) initially to lower-power regions during exploration, e.g., (250 W/min, 2000 °C) at Iteration 3 and (1224 W/min, 1200 °C) at Iteration 9, before the remaining uncertainty concentrated again near 5000 W/min by Iteration 14. With each iteration, uncertainty is systematically reduced, ultimately converging to below 10℃.

Notably, even when the topology of the selected sample changes in later iterations (e.g., from square at iteration 3 to hexagon at iteration 14), the maximum uncertainty decreases in a similar manner across topologies, reducing from ~11-20℃ to 8-9℃. This behavior indicates that hotspot temperature responses across the design space are strongly correlated through the latent variables, allowing information to flow between different qualitative choices. This is further explored in Section 3.1.2 via the 2D latent space relationship analysis. Additionally, a greater number of infill points (eight in total) are selected for the hexagon topology, which can be attributed to the reduced inter-susceptor spacing (<1 mm) that locally intensifies the MW EF, leading to higher variance in hotspot formation (Section 3.1.3). In comparison, the LVGP-BO framework adaptively selected five post-LHS training points for the square topology and only one for the pentagon topology.

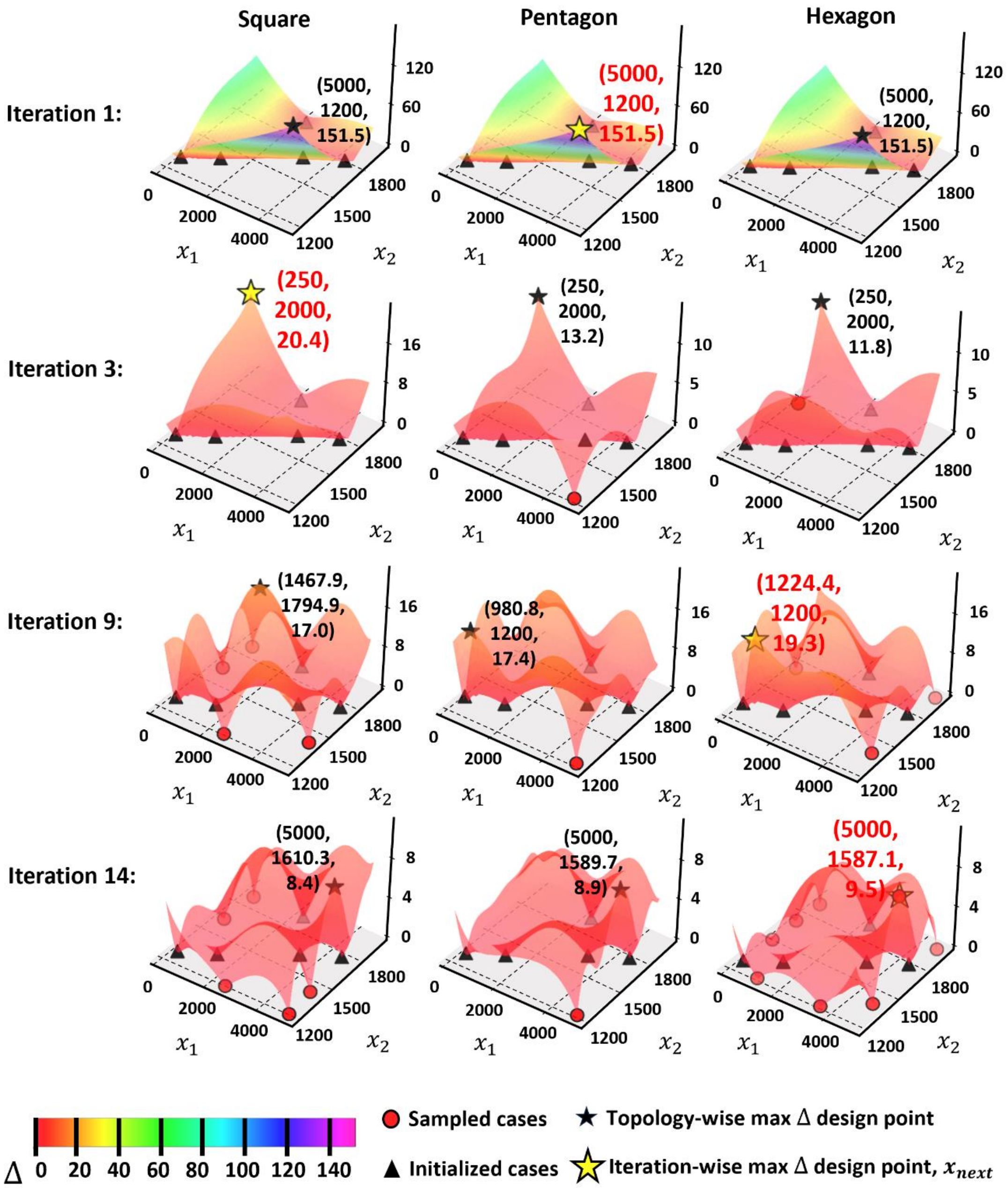

**Fig. 5** Spatial evolution of the combined maximum hotspot temperature uncertainty ($\Delta$ in °C) across the MW power rate ($x_1$) - maximum assembly temperature ($x_2$) design space predicted by the LVGP-1 model. Snapshots at iterations 1, 3, 9, and 14 illustrate the progressive reduction and localization of uncertainty, with black and red annotations indicating the maximum uncertainty at each topology and iteration for next design point, respectively. The sequence highlights how adaptive infill sampling systematically refines the model, leading to convergence of the maximum uncertainty to below 10 °C.

### *3.1.2 Hotspot response surfaces over design space*

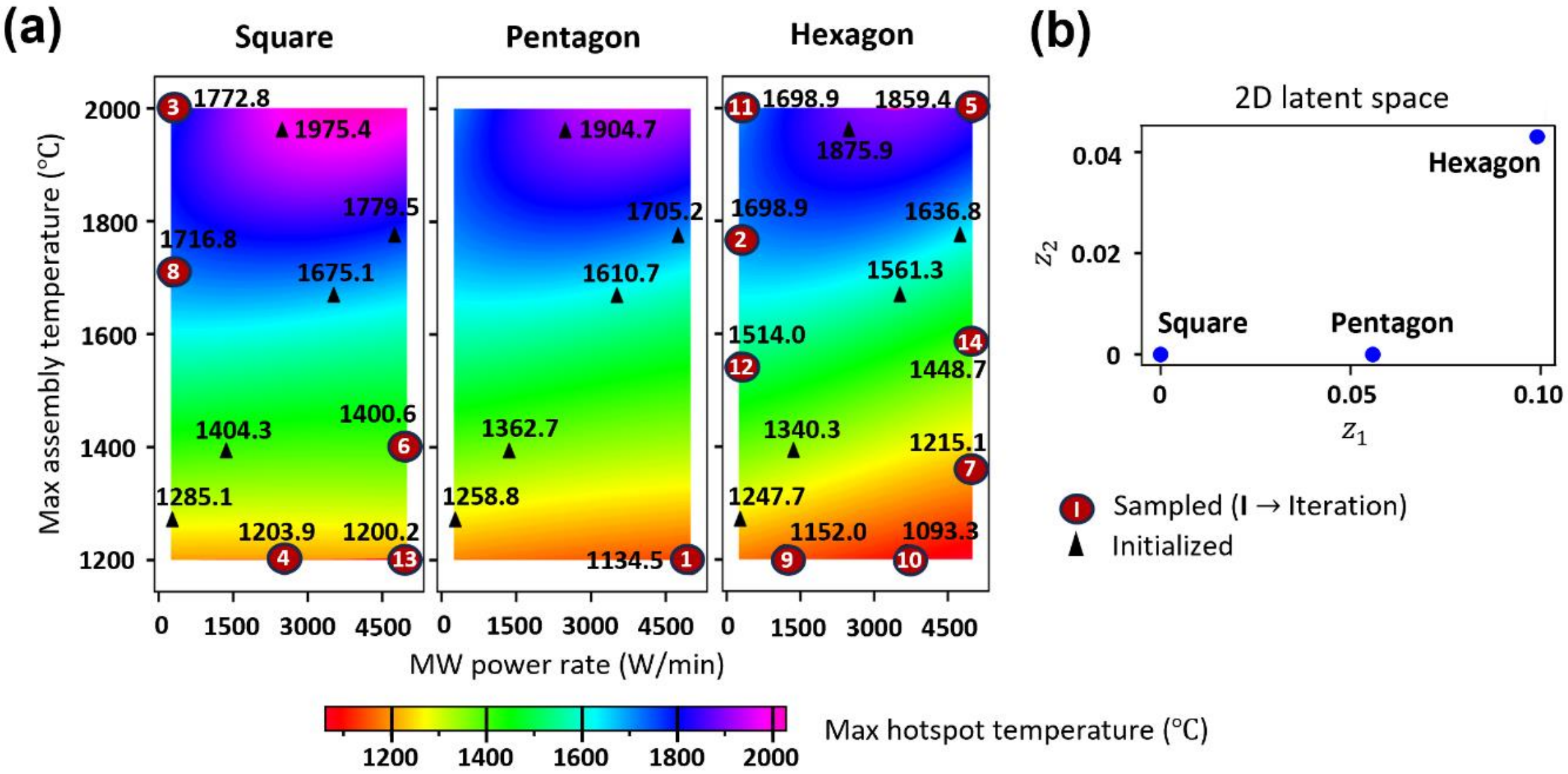

**Fig. 6** (a) Hotspot temperature maps fitted and predicted by LVGP-1 model over the design space, showing operating windows as a function of MW power ramp rate and maximum assembly temperature for different susceptor topologies. (b) 2D latent space representation learned by the LVGP-1 model, illustrating the relationships between susceptor topologies based on their hotspot temperature responses across the design space.

After convergence, hotspot response maps over the design space (Fig. 6a) reveal that distinct operating windows lead to different maximum hotspot temperatures across the susceptor topologies. Across the three topologies, the predicted maximum hotspot temperature spans approximately 1093-1975 °C, increasing primarily with maximum assembly temperature while showing a weaker dependence on MW power rate. Across the 14 sequentially sampled cases, the model explores hotspot temperatures from 1093.3 °C to 1772.8 °C, covering both low and high temperature regions of the design space. These results highlight the critical role of geometry in governing hotspot behavior. At higher MW power ramp rates (>4500 W/min), the hexagon topology exhibits improved performance in terms of reduced peak hotspot temperatures. However, this reduction is accompanied by an increase in EF intensification within the susceptor-sample assembly, which broadens the spatial extent of hotspot regions, as discussed further in Section 3.1.3. This behavior can be attributed to amplified transient EF under aggressive power ramping, which redistributes MW energy across multiple localized regions in the assembly (Birnboim et al., 1998), leading to a lower peak temperature but a more spatially distributed hotspot pattern.

In contrast, the pentagon topology required fewer adaptive evaluations because its strong correlation with other topologies enables it to leverage information from their data. The 2D latent-space representation learned by the LVGP-1 model (Fig. 6b) further clarifies this behavior, showing that uncertainty associated with the pentagon configuration is largely captured through the mapped responses of the square and hexagon topologies. The pentagon occupies an intermediate position in the latent space, indicating that its hotspot behavior is correlated with, and lies between, the responses of the other two configurations.

Overall, these results demonstrate that the learned latent space captures the underlying hotspot physics in a physically meaningful manner, with relationships strongly governed by geometric similarity susceptor arrangements. The square and hexagon topologies occupy more distant positions in the latent space, reflecting their less closely related hotspot responses across the design space.

### *3.1.3 Concentrated fields and hotspot regions*

Fig. 7 visualizes hotspot regions within the sample-susceptor assembly for representative cases corresponding to the square (Iteration 13), pentagon (Iteration 1), and hexagon (Iteration 14) topologies. Because each adaptive iteration corresponds to a numerically and mesh-converged multiphysics simulation, these sampled cases provide physically representative hotspot locations without requiring additional simulations at new design points. At this mesh-converged resolution, 148, 158, and 258 nodes showed the top 1% EF-intensified hotspot zones in square, pentagon, and hexagon topologies, respectively. While the exact hotspot coordinates depend on the mesh resolution used in the mesh-converged multiphysics simulations for the three topologies detailed in our previous work (Aman et al., 2026), only minor positional shifts arise due to discretization and solver event timing. Importantly, the spatial extent of the hotspot regions remain unaffected.

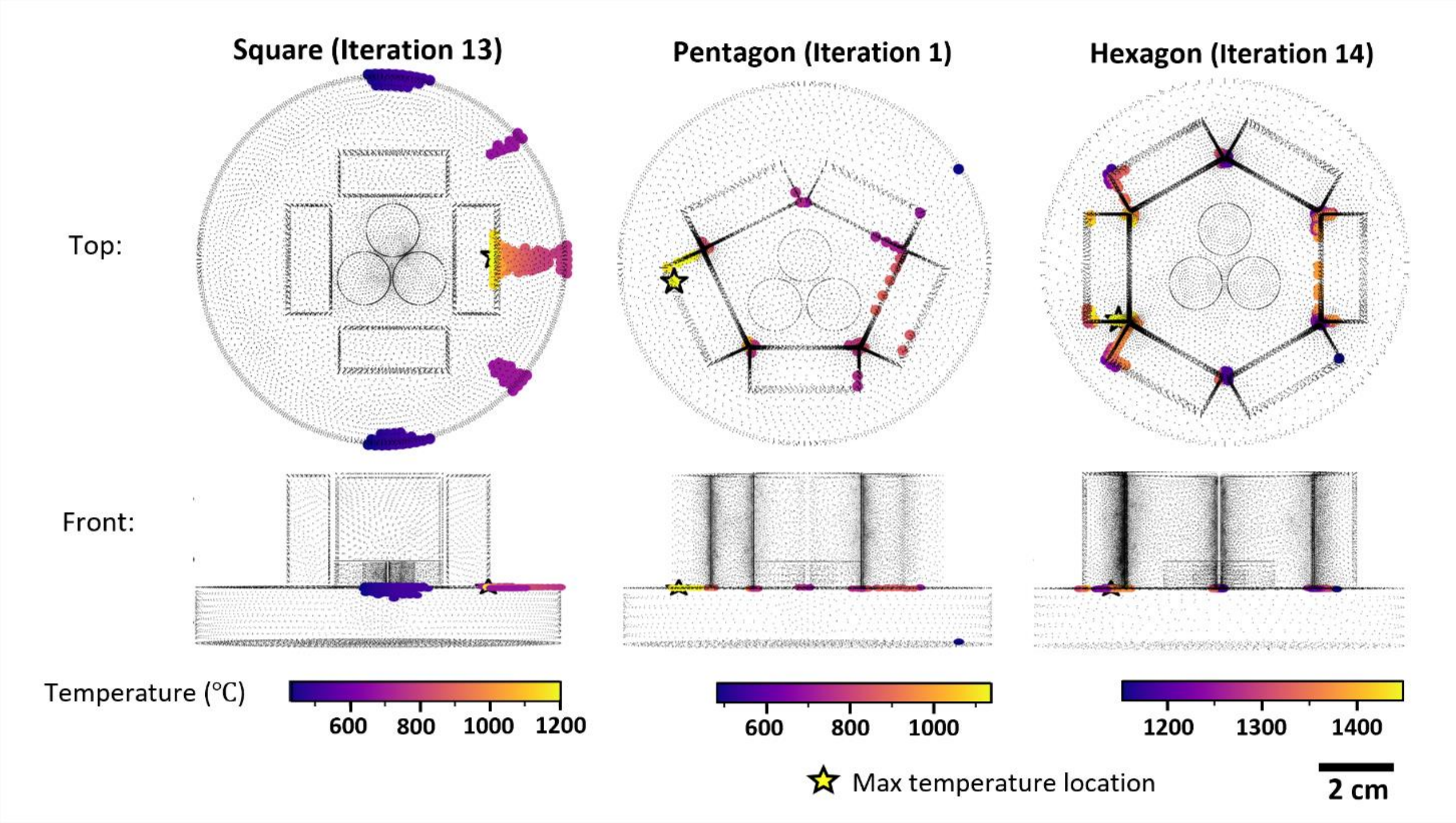

**Fig. 7** Visualization of the top 1% EF-intensified regions within the sample-susceptor assembly, showing rectangular SiC susceptors, circular $Al_2O_3$ samples, and the MW waveguide located on the right middle (as seen from top) side from which MWs are incident. The top 1% EF regions are shown to highlight localized field intensification associated with hotspot formation. For visualization clarity, these regions are intentionally enlarged by a factor of 125 relative to the node size. The physical locations of hotspot regions remain unaffected, as EF intensification occurs over finite spatial regions rather than isolated points (here, 148, 158, and 258 for square, pentagon, and hexagon, respectively), and the underlying field distributions are mesh converged.

Across all three topologies, the maximum hotspot temperature consistently appears in front of the multimode reactor waveguide, indicating that these extreme hotspots occur where MWs travel nearly equal path lengths and therefore superpose constructively (Grebenev & Kazarin, 2024). Fig. S4 (Online Resource) further shows that increasing MW power ramp rates to 5000W/min lead to stronger EF intensification (0.11, 0.18, and 0.30 MV/m for square, pentagon, and hexagon, respectively), across iterations while examination of local EF magnitudes for identical quantitative design variables across the three topologies reveals clear differences in field uniformity.

Changing the susceptor topology redistributes the standing-wave pattern within the multimode MW reactor. In the square topology (Fig. 7), the top 1% EF-intensified regions predominantly occur near the edges of the crucible and adjacent susceptors. For the pentagon topology (Fig.

7), EF intensification is observed primarily at SiC susceptor corners and within smaller inter-susceptor gaps. Because SiC susceptors are the dominant MW absorbers due to combined dielectric and ohmic losses, hotspot regions consistently form near SiC surfaces. In the hexagon topology (Fig. 7), where the number of susceptors increases and the inter-susceptor spacing further decreases to < 1mm, hotspot regions become increasingly dominated by SiC-SiC interactions rather than crucible edge effects. We further verified that, for a given topology, the spatial locations of hotspot regions remain consistent across all quantitative design cases, indicating that hotspot location is primarily governed by geometry rather than quantitative operating conditions. Fig. S5 (Online Resource) illustrates this behavior across operating temperatures from 800℃ to 2000℃ at MW power ramp rates of 250, 2500, and 5000 W/min.

Front-view visualizations (Fig. 7) further reveal that hotspots preferentially occur near the insulation base and at the SiC susceptor-crucible interface. This can arise from EF localization at geometric discontinuities such as edges, interfaces, and gaps, combined with the assumed thermally insulating crucible base boundary condition, which limits heat dissipation from SiC susceptors and promotes localized heat accumulation. This is particularly detrimental to the fiber insulation and crucible, which are susceptible to degradation, cracking, or melting under excessive thermal loading.

## ***3.2 Sample temperature***

### *3.2.1 Uncertainty convergence and validation*

Similar to the hotspot temperature prediction, the maximum sample temperature response surface converged after 14 iterations using the adaptive LVGP-BO framework. Fig. 8a presents the uncertainty convergence profile for the sample temperature LVGP-2 model. Transient increases in uncertainty are observed when the algorithm explores previously unsampled regions of the design space. These increases arise because updates in one topology modify the inferred global response surface to preserve continuity across the latent variables. As a result, uncertainty temporarily increases in the topologies until subsequent iterations refine the surface (Fig. 9). A smaller increase in uncertainty observed at iteration 8 corresponds to the first instance in which the algorithm sampled a design point fully within the interior of the quantitative design space, rather than along the boundaries defined by MW power rate or maximum assembly temperature. This marks the onset of interior stitching of the response surface after the boundary behavior had already been established (Fig. 10).

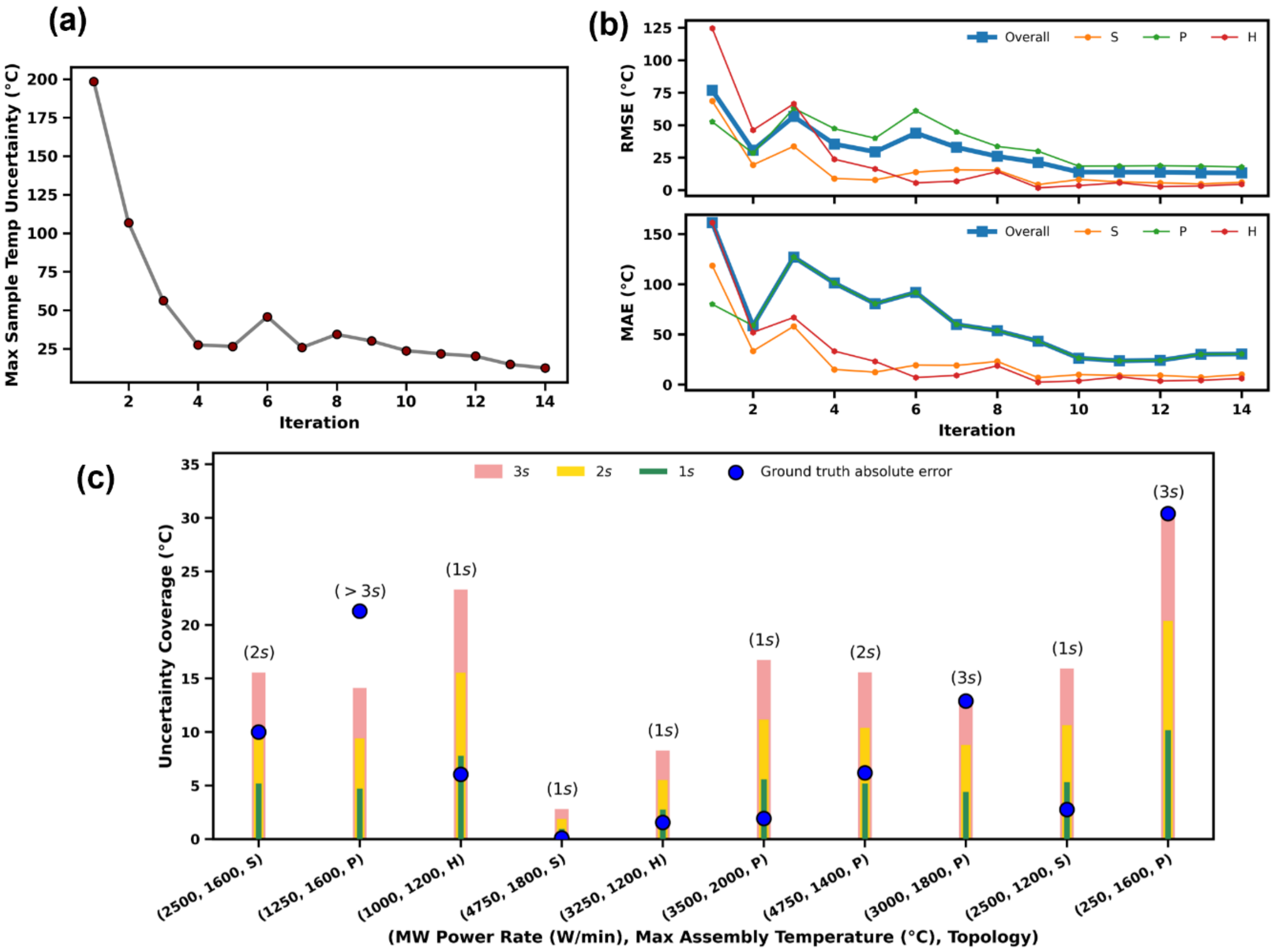

**Fig. 8** (a) Convergence of the LVGP-2 model using maximum (max) sample temperature (temp) uncertainty reduction as the objective function. (b) Validation of the LVGP-2 model against ground truth simulation data. (c) Uncertainty coverage plot evaluating model calibration by comparing prediction error at each independent validation point with the corresponding LVGP-2 predictive intervals of $1s$, $2s$, and $3s$, where $s$ is the predicted standard deviation. S: Square, P: Pentagon, H: Hexagon.

Fig. 8b demonstrates the predictive accuracy of the converged LVGP-2 model against unseen ground truth simulation data, with the overall RMSE and MAE reduced to ~20℃ and ~40℃, respectively. As observed for hotspot temperature prediction, minor increases in overall and topology-wise RMSE and MAE at the $3^{rd}$ and $6^{th}$ iterations reflect spatial variations in the response surface, where some validation points lie farther from newly appended training points at those iterations. At the final iteration, 50% of the validation points fall within 1*s*, 70% within 2*s*, and 90% within 3*s* of the LVGP-2 predictive mean, indicating strong uncertainty coverage across the independent validation set (Fig. 8c).

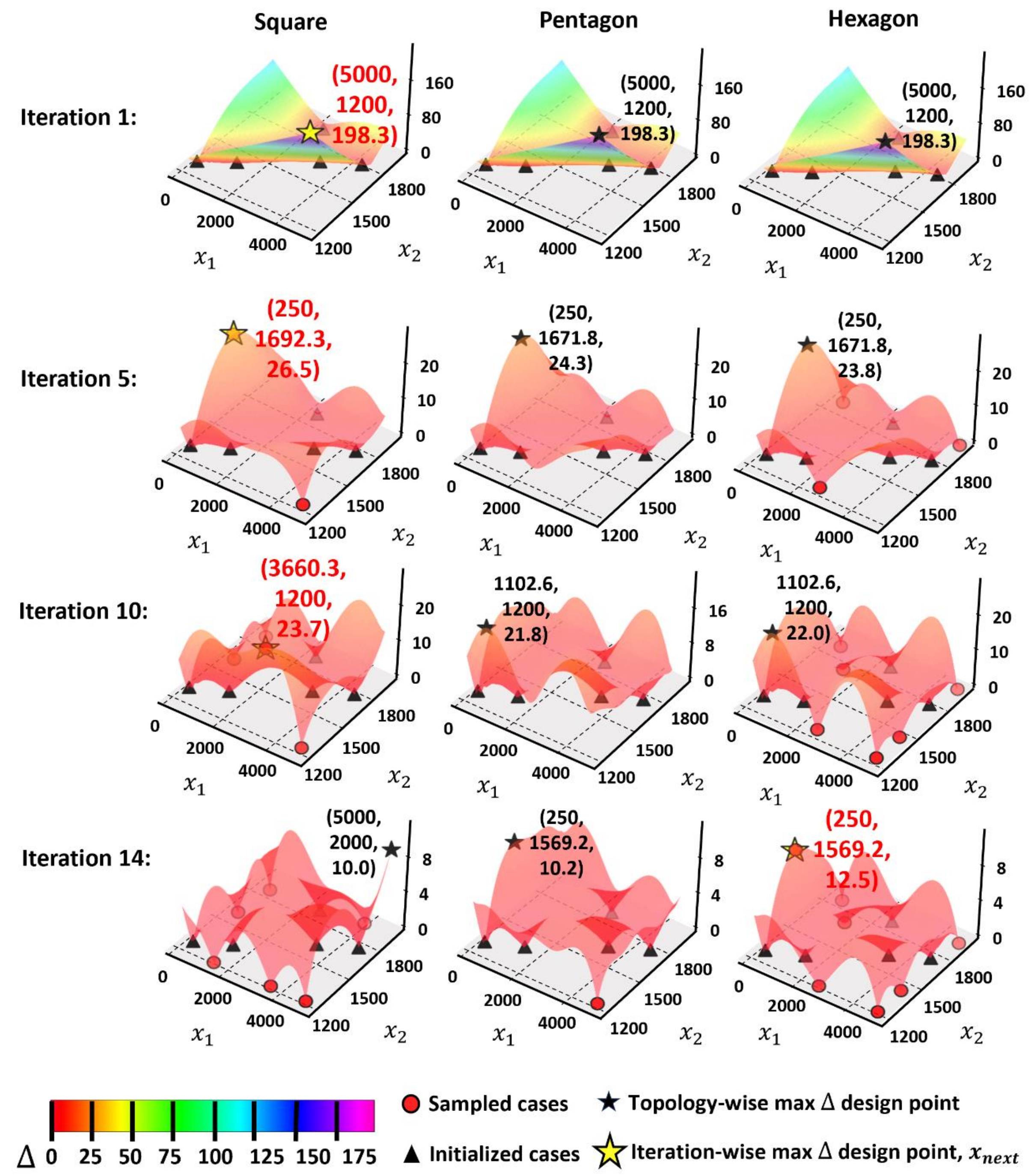

**Fig. 9** Spatial evolution of the combined maximum sample temperature uncertainty (Δ in ℃) across the MW power rate ($x_1$) - maximum assembly temperature ($x_2$) design space predicted by the LVGP-2 model. Snapshots at iterations 1, 5, 10, and 14 illustrate the progressive reduction and localization of uncertainty, with black and red annotations indicating the maximum uncertainty at each topology and iteration for next design point, respectively.

Fig. 9 further illustrates the evolution of model uncertainty through snapshots of the uncertainty surface at iterations 1, 5, 10, and 14. Across 14 BO iterations, the maximum uncertainty ($\Delta$) decreased from 198.3°C at Iteration 1 to 10.0-12.5°C at Iteration 14, corresponding to an approximately 95% reduction across the three topologies. The iteration-wise maximum shifted from (5000 W/min, 1200 °C) initially to lower power and varying temperature regions during exploration, e.g., (250 W/min, 1692 °C) at Iteration 5 and (3660 W/min, 1200 °C) at Iteration 10, before reaching (250 W/min, 1569 °C) for the hexagon at Iteration 14. While the algorithm successfully reduces the maximum uncertainty to near 12℃, residual spatial variability in uncertainty remains across the design space, indicating that the model has not been fully exploited. Further exploitation through additional iterations would continue to reduce uncertainty but would require additional multiphysics simulations, contrary to the primary objective of minimizing computational cost.

### *3.2.2 Sample temperature response surfaces over design space*

The sample temperature response surfaces over the design space are shown in Fig. 10 for all three susceptor topologies. Across the three topologies, the predicted maximum sample temperature spans approximately 634-1608 °C, increasing with maximum assembly temperature but generally decreasing with increasing MW power rate. Across the 14 sequentially sampled cases, sample temperatures range from 633.5 °C to 1607.6 °C, capturing both low and high temperature regions of the design space. The sample temperature is consistently lower than hotspots and nearby SiC susceptor components (Fig. 6a) by ~200-400℃ at <2000 W/min modest ramp rates and ~400-600℃ at >4000 W/min aggressive ramp rates. Aggressive power ramping provides insufficient time for heat generated within the surrounding SiC susceptors to transfer to the centrally located $Al_2O_3$ sample, primarily via conduction and radiation. Consequently, despite high instantaneous power input, the sample temperature remains comparatively ~200°C lower than modest MW power ramp rates. This effect of MW power ramp rate highlights a defining characteristic of the hybrid MW heating mechanism.

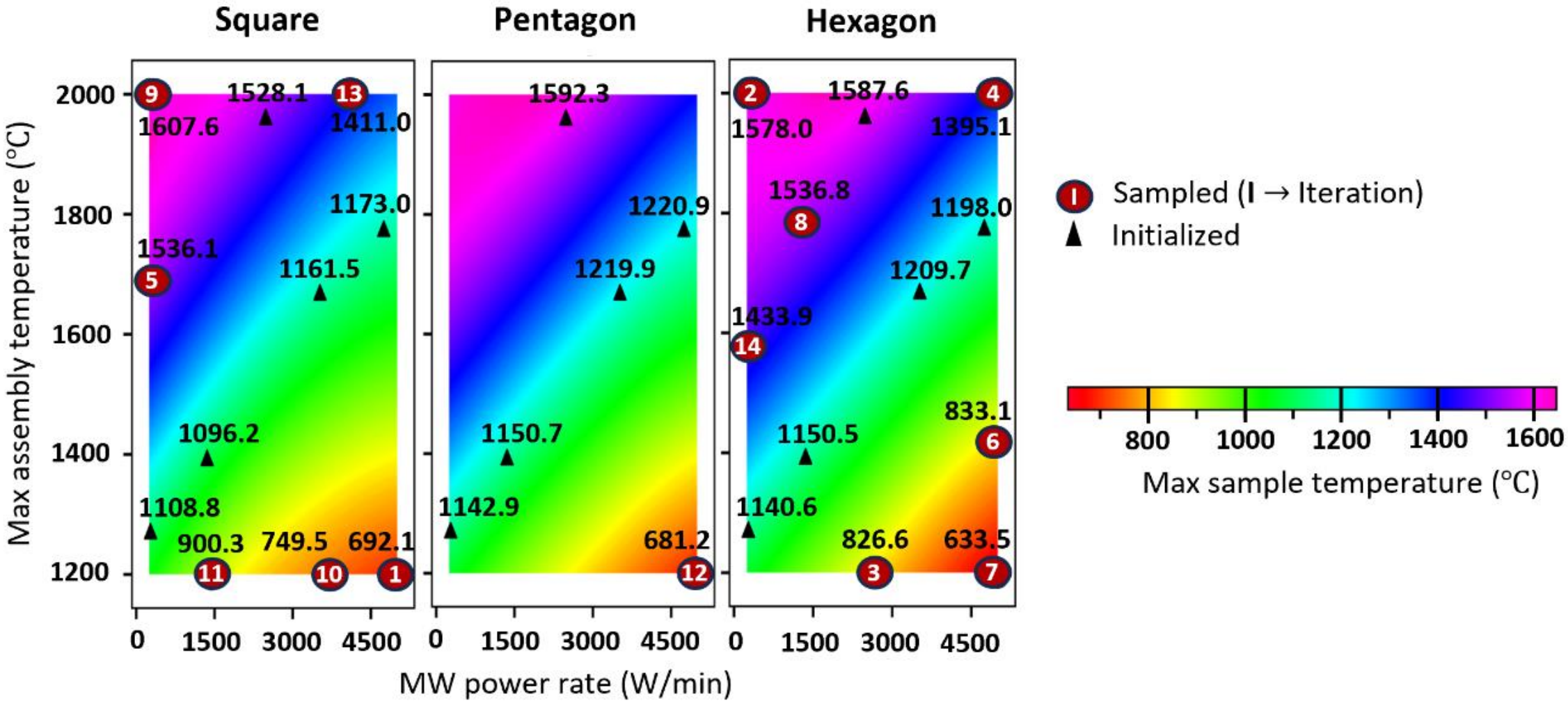

**Fig. 10** Sample temperature maps fitted and predicted by LVGP-2 model over the design space, showing operating windows as a function of MW power ramp rate and maximum assembly temperature for different susceptor topologies.

Across all configurations, the sample temperature also increases with maximum assembly temperature. This dependence is expected, as higher target temperatures correspond to longer MW energy absorption durations, inherently promoting greater heat transfer to the ceramic sample during sintering. Topology-wise, the hexagonal configuration exhibits slightly higher sample temperatures over much of the design space. This behavior can be attributed to its more closed susceptor enclosure, which enhances radiative exchange and conductive heat transfer to the sample.

Fig. 11a presents the 2D latent space representation learned by the LVGP-2 model when sample temperature is treated as the response. A clear separation between the hexagon and square topologies is observed again, indicating a strong qualitative distinction in their sample heating behavior. This separation can be attributed to increased EF localization and the presence of multiple hotspot regions in the hexagon topology (Fig. 7), which give rise to different heat-transfer pathways to the sample (Hu et al., 2021). Notably, this occurs even though the overall monotonic trends in sample temperature across the design space remain similar to those of the square topology, as shown in Fig. 10. The pentagon topology occupies an intermediate position in the latent space, reflecting its transitional behavior between the square and hexagon configurations.

### *3.2.3 Temperature differences in the ceramic sample*

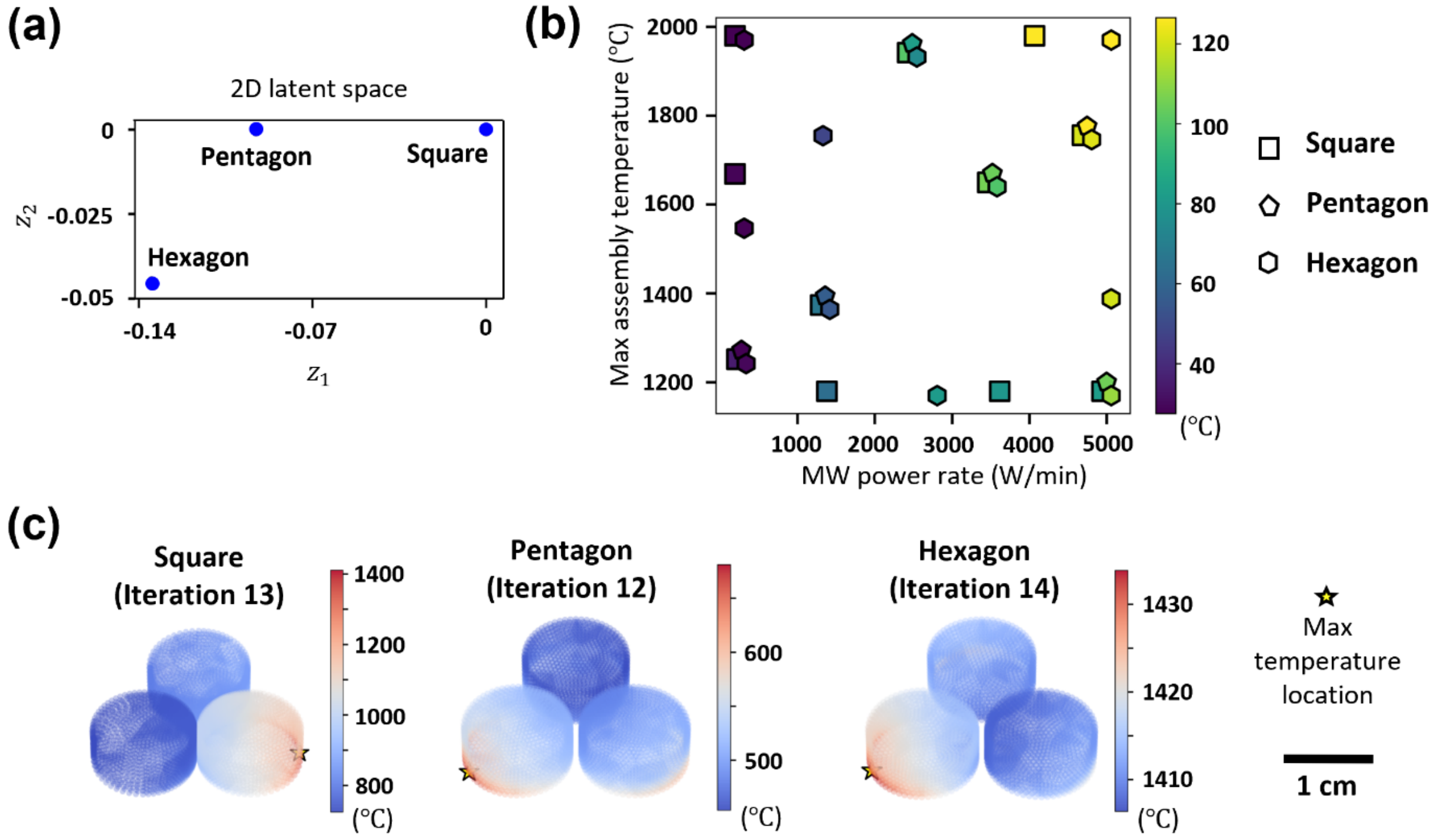

**Fig. 11** (a) 2D latent space representation learned by the LVGP-2 model, illustrating the relationships between susceptor topologies based on their sample temperature responses across the design space. (b) Sample temperature differences mapped over the design space for the 29 mesh-converged simulated cases. Overlapping points are shown with a small offset for clarity. (c) Visualization of temperature distributions within the sample for representative cases. The MW waveguide is located on the right side of this 40° elevated view.

Fig. 11b shows that temperature differences within the ceramic sample are smallest at lower MW power ramp rates and increase progressively as the ramp rate rises. This behavior arises because aggressive MW power ramping (>4000 W/min) elevates assembly temperatures rapidly, not only limiting time for heat transfer to the sample but also leaving insufficient time for heat conduction within the ceramic sample itself to equilibrate its temperature. Furthermore, configurations with a greater number of SiC susceptors create a more uniformly heated enclosure around the sample, which reduces temperature differences to ~20°C under otherwise identical operating conditions.

Fig. 11c illustrates the spatial temperature distributions within the three-pellet sample system for representative design cases selected from LVGP-2 iterations, each corresponding to a numerically converged simulation. In the hybrid MW heating configuration, the temperature field within the sample exhibits an inverse bulk-heating characteristic, where higher temperatures occur near regions influenced by adjacent hotspot zones (Fig. 7). Small shifts in the reported temperature field can arise from solver stop-event timing, which depends on event root-finding and time-step quantization (Teixeira et al., 2023). Additionally, because the reported maximum temperature location is determined as the mesh node with the highest temperature, near-degenerate temperature values across adjacent nodes can result in minor coordinate variations.

### *3.3 Safe operating design space*

When designing safe operating conditions for MW sintering, it is insufficient to rely solely on the temperature measured at the sample surface using a pyrometer. In hybrid MW sintering systems, temperatures near the SiC susceptors can be substantially higher than the measured sample temperature (Rybakov et al., 2013) and may lead to local melting, degradation, or damage to the crucible and insulation pack. Therefore, an effective strategy must simultaneously minimize hotspot temperatures while achieving sufficiently high sample temperatures for densification.

Fig. 12a presents the safety score maps over the design space, constructed by combining the predicted responses from the LVGP-1 and LVGP-2 models. Across the three topologies, safety scores span approximately 0.33-0.93, with the highest scores concentrated at low power ramp rates (~1000 W/min), particularly for the pentagon and hexagon designs (up to 0.88 and 0.87, respectively). The square topology shows a pronounced low safety region at 1800-2000 °C and ~3000-4000 W/min, reaching scores of approximately 0.43-0.49, whereas pentagon and hexagon exhibit smoother decreases in safety score with increasing power ramp rate. Lower safety scores observed across wide operating windows in the square topology primarily arise from reduced sample temperatures with a secondary contribution from elevated hotspot temperatures, particularly at higher MW power ramp rates (Fig. 6a). This can be attributed to limited redistribution of intensified EF due to a smaller number of susceptors. In contrast, the pentagon and hexagon topologies more frequently exhibit higher safety scores due to their more closed susceptor enclosures. However, these benefits come with a trade-off. In the pentagon and hexagon configurations, the presence of multiple localized hotspot regions near the sample-susceptor assembly (Fig. 7) leads to less repeatable heating pathways (Hu et al., 2021). As MW power ramp rates increase, EF localization intensifies as shown in Fig. S4 (Online Resource), causing heat to be redistributed toward the sample in a less controlled manner. This variability complicates process control and recipe transfer. Furthermore, Fig. 12b presents the sensitivity analysis of the score and confirms that the topology-wise trends remain consistent across the 75°C-175°C overheating tolerance range. The corresponding score maps for each overheating tolerance are provided in Fig. S6 (Online Resource).

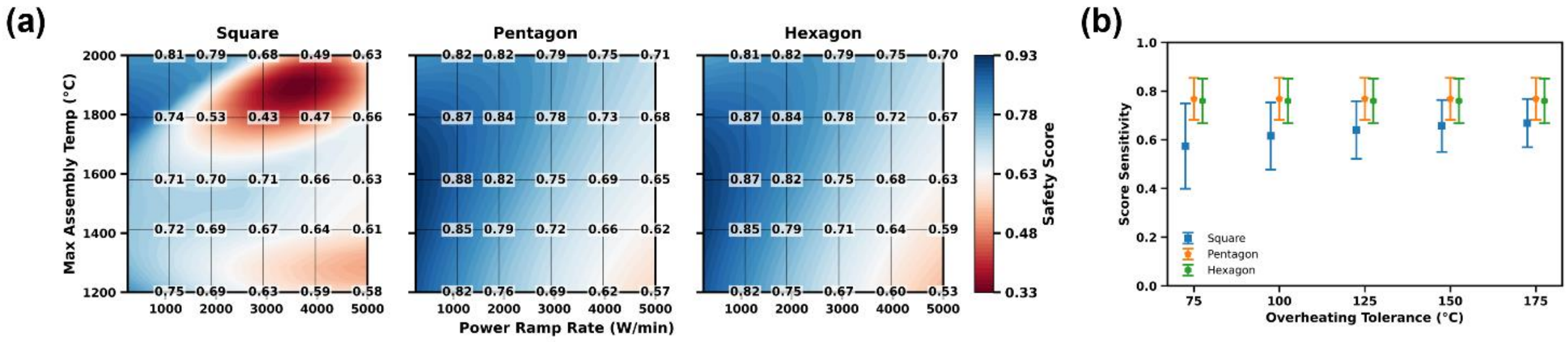

**Fig. 12** (a) Safety score maps, obtained using an overheating tolerance ($T_t$) of 125°C, illustrating safe and unsafe operating regions across the design space for the three susceptor topologies in hybrid MW sintering. (b) Score sensitivity analysis using overheating tolerances ($T_t$) of 75°C, 100°C, 125°C, 150°C, and 175°C.

To achieve sample temperatures exceeding 1500°C, required for high densification in ceramic sintering, the pentagon and hexagon configurations provide larger regions of nominally safe operation. However, the square topology offers more predictable and repeatable heating pathways with inherently fewer severe hotspots. By carefully avoiding low-score operating regions, the square configuration can still achieve high safety scores, corresponding to elevated sample temperatures without incurring detrimental hotspot formation within the assembly.

# 4 Conclusion

This work demonstrates that Bayesian inference enables efficient adaptive sampling to create models that accurately capture and can thus be used to guide control over hotspot behavior in ceramic MW sintering. By embedding qualitative susceptor geometries into a 2D quantitative latent space, we reveal that susceptor geometry is a first-order design variable governing both hotspot formation and sample heating. The adaptive LVGP-BO framework mapped these effects across the MW design space using only 29 multiphysics simulations, orders of magnitude fewer than a conventional parametric sweep, while achieving predictive accuracies of ~10-40°C for unseen cases and converging model uncertainty to ~10-12°C.

Physically, the hexagonal susceptor topology exhibited the highest hotspot variability, requiring 7-8 adaptive infill samples to resolve due to its sub-millimeter inter-susceptor spacing that locally intensifies EFs up to ~0.30 MV/m. This tighter enclosure broadens hotspot regions from ~148 nodes (square) to ~258 nodes (hexagon). Across all topologies, hotspot maxima consistently appear in front of the waveguide and near the susceptor-crucible interface, where EF concentration creates the greatest risk of crucible and insulation damage. In contrast, aggressive MW ramping (>4000 W/min) limits heat transfer time, reducing sample temperatures by ~200°C despite >1 kW input power. Using the learned maps, we identified safe operating regions that jointly balance heating efficiency and hotspot risk, critical because pyrometers measure only sample temperature while damaging hotspots may occur elsewhere. The square topology offers more predictable and repeatable heating with fewer severe hotspots. Expanding the framework to higher-order symmetric susceptor geometries (e.g., multi-sided polygonal or cylindrical designs), remains a point of future investigation. This can further improve electric and thermal field averaging and strengthen framework’s general applicability. Moreover, this framework focused on computational models to validate its effectiveness for a given data source, providing us with a future scope of exploring multi-fidelity fusion of both experimental and simulation data. This framework motivates future work on closed-loop monitoring, predictive control, and system integration (Kumar et al., 2023), that can enable in-operation tuning of the sintering process with minimal human intervention.

## Statements and Declarations

**Competing Interests:** The authors have no competing interests to declare that are relevant to the content of this article.

**Funding:** This work was supported by the US National Science Foundation CAREER Award (CMMI1751605).

**Ethical Approval:** Not applicable.

**Data availability:** The LVGP-BO MATLAB code can be accessed in the GitHub repository at the link https://github.com/ideal-nu/MOF-LVGP-MOBBO. COMSOL models for hotspot mapping are available upon request from the corresponding author.

**Author Contributions:** Conceptualization: Bashu Aman; Methodology: Bashu Aman, Liwei Wang; Formal analysis and investigation: Bashu Aman, Liwei Wang; Writing – original draft preparation: Bashu Aman; Writing – review and editing: Bashu Aman, Liwei Wang, B. Reeja-Jayan; Funding acquisition: B. Reeja-Jayan; Resources: Liwei Wang, B. Reeja-Jayan; Supervision: Liwei Wang; B. Reeja-Jayan.